\documentclass[14pt,a4paper]{article}
\usepackage[margin=1in]{geometry}
\usepackage{amsmath,amssymb,caption,subcaption}
\usepackage{cite,xcolor,float}
\usepackage{setspace}
\usepackage{booktabs}
\usepackage{tikz}
\usepackage{algorithm}
\usepackage{algpseudocode}
 \usepackage[font=footnotesize]{caption}

\title{\textbf{Inverse Identification of the Deborah Number in Non-Isothermal Rolie-Poly Melt Spinning Using Physics-informed neural networks}}

\author{
Sourav Banerjee$^{1,*}$, Renu Dhadwal$^{2}$ and Satyananda Panda$^{1}$\\[6pt]
\small $^1$Department of Mathematics, National Institute of Technology Calicut, Kozhikode 673601, India\\
\small $^2$Centre for Mathematical Modelling, FLAME University, Pune 412115, India\\
\small $^*$Corresponding author: \texttt{sourav\_p220128ma@nitc.ac.in}
}

\date{}

\begin{document}

\maketitle

\begin{abstract}
Identifying material and process parameters from in-line measurements remains a long-standing challenge in polymer fiber manufacturing. In the present study, an Inverse Physics-Informed Neural Network (IPINN) framework is introduced for the non-isothermal melt spinning of entangled polymer melts, governed by the non-stretching Rolie–Poly constitutive equation, to estimate fiber-processing parameters from experimental data. A numerical forward solver is first employed to investigate the influence of the model parameters on the fiber variables and identify the most influential parameter. Subsequently, synthetic data generated by the forward solver are used to estimate the selected parameter using the IPINN framework and to assess its robustness under varying noise levels. Finally, the same IPINN framework is applied to the available experimental data, and the resulting numerical solution is compared with the experimental measurements.
\end{abstract}


\section{Introduction}
In the era of advances in machine learning (ML) and artificial intelligence (AI), a central challenge for mathematicians and engineers is to develop a neural-network-based mathematical scheme to solve complex nonlinear systems as an alternative numerical technique that yields accurate, robust, and interpretable predictions. Over the past five decades, supervised learning has matured substantially; by contrast, many advances in unsupervised and self-supervised learning have accelerated primarily over the last decade. Traditional numerical methods, such as finite difference, finite element, and finite volume methods, have been widely employed to solve ordinary and partial differential equations (ODEs and PDEs). However, these methods may become computationally expensive when dealing with highly nonlinear systems, high-dimensional problems, complex geometries, and multiphysics interactions. In this context, deep learning has emerged as an alternative computational framework for approximating solutions of differential equations. 

Neural networks possess the ability to approximate complex nonlinear functions and can therefore be employed to represent unknown solutions of mathematical models. Early attempts to use neural networks for solving differential equations can be traced to the works of Lee and Kang~\cite{lee1990neural}, Dissanayake and Phan-Thien~\cite{dissanayake1994neural}, and Lagaris et al.~\cite{lagaris1998artificial}. These studies demonstrated that neural networks could approximate solutions of differential equations by incorporating the governing equations and associated boundary conditions into an optimization framework. With the growth of computational power and of automatic differentiation~\cite{baydin2018automatic}, which evaluates derivatives of a network output with respect to its inputs exactly and efficiently, neural-network methods for differential equations have received considerable attention. The Deep Ritz Method~\cite{e2018deep} represents the solution by a deep network and minimizes the variational energy of the problem, and so it applies to partial differential equations (PDEs) that admit a variational formulation. The Deep Galerkin Method~\cite{sirignano2018dgm} instead minimizes the residual of the differential operator, together with the initial and boundary conditions, at randomly sampled points, which makes it mesh-free and suitable for high-dimensional problems. These approaches established a connection between classical numerical methods and modern deep learning techniques, providing new possibilities for solving complex differential equations.

A significant development in this direction was the introduction of physics-informed neural networks (PINN) by Raissi et al.~\cite{raissi2019physics}, which provide a systematic way of incorporating physical laws and mathematical models directly into neural-network training for both forward and inverse problems. In the forward problem, the parameters of the governing equations are known, and the network approximates the solution; in the inverse problem, some parameters are unknown and are identified from measured data.  The unknown parameters are treated as additional trainable variables and are determined together with the network parameters by minimizing a loss that combines the residuals of the governing equations with the data misfit. Raissi et al.~\cite{raissi2019physics} demonstrated this by recovering the unknown coefficients of the Burgers equation from scattered data, training the network and the coefficients jointly with the L-BFGS optimizer. The inverse approach was later used to infer velocity and pressure fields from flow-visualization data alone~\cite{raissi2020hidden}. 

In the present study, we employ a similar inverse formulation for parameter estimation, incorporating the non-isothermal, non-stretched Rolie-Poly (nnRP) fiber-spinning model, proposed in a recent study by Banerjee et al.~\cite{banerjee2027}, based on the Rolie-Poly (RP) constitutive equations by Likhtman and Graham~\cite{likhtman2003simple}, derived from the molecular tube theory of Doi and Edwards~\cite{doi1978dynamics}, an attractive constitutive framework for studying complex flows of entangled polymeric materials. In particular, the RP model can be readily incorporated into various flow configurations and processing parameters, enabling investigation of the interplay among molecular relaxation, deformation, and stress development in polymer-processing applications~\cite{cao2015analysis}. We first identify the most influential fiber processing parameters and estimate their values using the Inverse-PINN (IPINN) method. 

The main contributions of this study are threefold. First, we use a numerical forward solver to identify the Deborah number, defined as the ratio of the reptation relaxation time to the characteristic flow time, as the most influential macromolecular parameter governing the nnRP fiber model. Second, we introduce an IPINN framework for the nnRP fiber model, in which the boundary conditions for the stress components are not explicitly prescribed. We demonstrate the robustness of this framework in estimating the Deborah number from synthetic datasets corrupted with Gaussian noise. Third, we apply the proposed methodology to estimate the unknown parameter from experimental velocity data and assess the model predictions by comparing the resulting velocity profile with the experimental measurements.

 The present work is organized as follows. Sec.~\ref{sec:model} describes the nnRP fiber-spinning model and summarizes its non-dimensionalization. Sec.~\ref{sec:rd} conducts a parameter analysis on the macroscale parameters of the fiber model and identifies the Deborah number to recover the underlying polymer relaxation characteristics from the observed spinning behaviour through the numerical boundary value solver. Sec.~\ref{sec:pinn} introduces the IPINN framework for the nnRP model and demonstrates its robustness in recovering the true Deborah number from synthetic data generated by the numerical forward solver. The methodology is then applied to in-line industrial melt-spinning measurements in Sec.~\ref{sec:industrial}, followed by the concluding remarks in Sec.~\ref{sec:con}.

\section{Melt spinning and mathematical model}\label{sec:model}
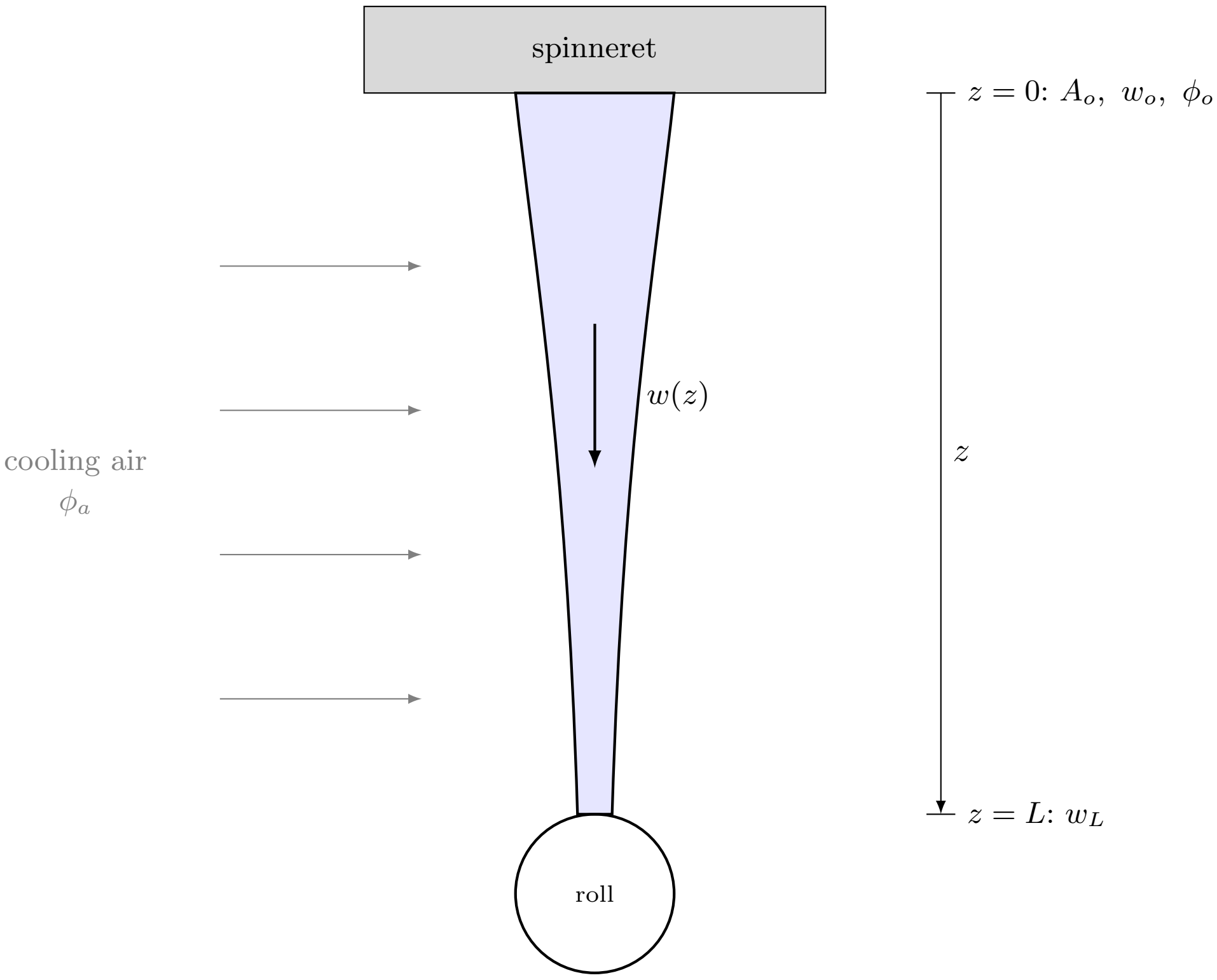
\begin{figure}[H]
\centering
\begin{tikzpicture}[>=latex,scale=1.5]
  \draw[fill=gray!30] (-1.6,0) rectangle (1.6,0.6); \node at (0,0.3) {\small spinneret};
  \draw[thick,fill=blue!10] (-0.55,0) .. controls (-0.42,-1.2) and (-0.2,-2.4) .. (-0.12,-5) -- (0.12,-5) .. controls (0.2,-2.4) and (0.42,-1.2) .. (0.55,0) -- cycle;
  \draw[thick] (0,-5.55) circle (0.55); \node at (0,-5.55) {\scriptsize roll};
  \draw[->] (2.4,0) -- (2.4,-5) node[midway,right] {$z$}; \draw (2.3,0) -- (2.5,0) node[right] {\small $z=0$:\ $A_o,\ w_o,\ \phi_o$}; \draw (2.3,-5) -- (2.5,-5) node[right] {\small $z=L$:\ $w_L$};
  \foreach \y in {-1.2,-2.2,-3.2,-4.2} {\draw[->,gray] (-2.6,\y) -- (-1.2,\y);}
  \node[gray,align=center] at (-3.6,-2.7) {\small cooling air\\ \small $\phi_a$};
  \draw[->,thick] (0,-1.6) -- (0,-2.6) node[midway,right=6.5pt] {\small \;\;$w(z)$};
\end{tikzpicture}
\caption{Schematic representation of the melt-spinning process.}
\label{fig:fpp}
\end{figure}

Melt-spinning is one of the most commonly used industrial techniques for producing artificial fibers, with novel applications in the textile industry, building and architecture, geotextiles, and the production of reinforced composite polymers. In this method, molten polymers are extruded vertically through a spinneret with small circular holes to draw fibers continuously. The liquid filament undergoes stretching, cooling, and solidification due to the interaction with the surrounding air. The solidified filament is wound up by a take-up roll at a speed higher than the mean extrusion velocity. The thread extension tends to align the molecules along the axis, resulting in a stronger structure upon solidification. A schematic diagram of the melt-spinning process is shown in Fig.~\ref{fig:fpp}.
The following subsection presents the formulation of a mathematical model for the melt spinning of non-isothermal, non-Newtonian polymer melts.

\subsection{Governing equations}\label{sec:ge}
We consider the steady, one-dimensional, uniaxial extensional flow of an entangled polymer melt along a vertical spinline of length $L$. The rheology of the melt is described by the non-stretching Rolie-Poly (nRP) constitutive model, and the spinning process by the non-isothermal fiber model of Banerjee et al.~\cite{banerjee2027}. Under the slender-body approximation, and neglecting air drag, viscous dissipation, and gravitational effects, the cross-section-averaged conservation equations for mass, axial momentum, and thermal energy in an axisymmetric cylindrical coordinate system are given by~\cite {langtangen1997derivation,renardy2018singular}
\begin{align}
  \frac{d M}{dz}& = 0,\label{eq:mass}\\
  M\frac{d w}{d z}
    &= \frac{d}{dz} \bigl[A ( \sigma_{zz} -  \sigma_{rr} )\bigr],\label{eq:mom}\\
  \rho\,C_p\, w \frac{d \phi}{d z}
    &= -\frac{2\sqrt{\pi}}{\sqrt{A}}\,h\,(\phi - \phi_a)\label{eq:eng}.
\end{align}
Here, $M = \rho A w$ is the mass flow rate, which is constant along the spinline; $w$ the axial velocity; $A$ the cross-sectional area; $\phi$ is the melt temperature; $\phi_a$ the ambient air temperature; $h$ the convective heat transfer coefficient; $\sigma_{zz}$ and $\sigma_{rr}$ the axial and radial normal stress components, respectively. The density is assumed to obey the thermal expansion law~\cite{papanastasiou1994high}, $\rho = \rho_o\bigl(1+\gamma(\phi-\phi_o)\bigr)$, where $\rho_o$ denotes the density of the molten polymer at the spinneret temperature, $\gamma$ is the thermal-expansion coefficient, $\phi_o$ is the inlet temperature, and $C_p$ is the specific heat of the fluid. The governing system is closed with the boundary conditions:
\begin{equation}
\begin{aligned}
  z = 0:& \quad A = A_o,\;\; w = w_o,\;\; \phi = \phi_o,\\
  z = L:& \quad w = w_L.
\end{aligned}
\label{eq:bc}
\end{equation}
That is, at the spinneret ($z=0$), the filament cross-sectional area, axial velocity, and melt temperature are prescribed as $A_o$, $w_o$, and $\phi_o$, respectively, whereas at the take-up location ($z=L$) the axial velocity is set to $w_L$. The stress components given in Eq.~\eqref{eq:mom} are described by the non-stretching RP constitutive model~\cite{banerjee2026}
\begin{equation}\label{eq:eqctv}
 (\vec{\nabla} \vec{q})\boldsymbol{\sigma} + \boldsymbol{\sigma}  (\vec{\nabla} \vec{q})^*-\big(\vec{q}\cdot \vec{\nabla}\big) \boldsymbol{\sigma}=\frac{1}{\lambda_d} \left( \boldsymbol{\sigma} - G\boldsymbol{I} \right) + \frac{2\,\big(\sigma_{zz}-\sigma_{rr}\big)}{3G}  \left[\boldsymbol{\sigma} + \beta \left(\boldsymbol{\sigma} - G\boldsymbol{I} \right) \right]\frac{dw}{dz}
\end{equation}
with
\begin{equation}
\label{eq:eqtr}
\mathrm{tr}(\boldsymbol{\sigma})=3G,
\end{equation}
where $\mathrm{tr}$ stands for the matrix trace operator. In Eq.~\eqref{eq:eqctv}, $\lambda_d$ is the reptation relaxation time, which represents the molecular orientation effect; $G$ is the melt shear modulus; and $\beta$ ($0 \leq \beta \leq 1$) is the convective constraint release (CCR) parameter~\cite{carter2016shear}. In extensional flow (\cite{langtangen1997derivation,renardy2018singular,dealy1971extensional}), the stress tensor is diagonal, $\boldsymbol{\sigma}=\operatorname{diag}\left(\sigma_{rr} , \sigma_{rr} , \sigma_{zz} \right)$, and the velocity gradient is $\vec{\nabla} \vec{q}=\operatorname{diag} \left(-\frac{1}{2}\frac{d w}{dz},-\frac{1}{2}\frac{d w}{dz},\frac{d w}{dz}\right)$.
The superscript $*$ is denoted as the transpose operator and $\boldsymbol{I}$ is the identity tensor. 
Eqs.~\eqref{eq:mass}–\eqref{eq:eng}, \eqref{eq:eqctv}, and \eqref{eq:eqtr}, together with the boundary conditions in \eqref{eq:bc}, formulate the nonisothermal, nonstretching Rolie–Poly (nnRP) fiber model.  The succeeding subsection presents the non-dimensionalization of the nnRP fiber model.

\subsection{Non-dimensionalization}\label{sec:nd}
To formulate the nnRP fiber model on a fixed unit domain, we introduce the dimensionless variables, denoted by an overbar and defined by the following scaling relations:
\begin{equation}\label{eq:ndr1}
z=L\bar{z},\quad \rho=\rho_o\bar{\rho},\quad
A=A_o\bar{A},\quad
w=w_o\bar{w},\quad
\phi=\phi_o\bar{\phi},\quad
\sigma_{zz}=G\bar{\sigma}_{zz},\quad
\sigma_{rr}=G\bar{\sigma}_{rr}.
\end{equation}
Applying the non-dimensionalization relations (Eq.~\eqref{eq:ndr1}) to the nnRP fiber model given in Subsec.~\ref{sec:ge}, and omitting the overbars on the resulting dimensionless variables yields the following system:
\begin{align}
  \frac{d}{dz}(\rho\,w\,A) &= 0,
    \label{eq:massdl}\\[4pt]
  \rho &= 1 + \nu(\phi - 1),
    \label{eq:rhodl}\\[4pt]
  \sigma_{zz} + 2\sigma_{rr} &= 3,
    \label{eq:tracedl}\\[4pt]
  D_1\,\rho\,w\,A\,\frac{dw}{dz}
    &= \frac{d}{dz}\!\bigl[A(\sigma_{zz}-\sigma_{rr})\bigr],
    \label{eq:momdl}\\[4pt]
  w\frac{d\sigma_{rr}}{dz}
    + \sigma_{rr}\frac{dw}{dz}
    &= -\frac{\sigma_{rr}-1}{\mathrm{De}}
      - \frac{2}{3}(\sigma_{zz}-\sigma_{rr})
        \bigl[(1+\beta)\sigma_{rr}-\beta\bigr]
        \frac{dw}{dz},
    \label{eq:ctdl}\\[4pt]
  \rho\,w\frac{d\phi}{dz}
    &= -D_5\,\frac{\phi - \phi_r}{\sqrt{A}},
    \label{eq:energydl}
\end{align}
where ${D}_1=\rho_o\,w_o^2/G$ is the inertia number, ${D}_5=\sqrt{(4\pi L^2h^2)/(\rho_o^2\, {C_p}^2\,A_o\, w_o^2)}$ the heat-convection parameter, ${\phi}_r=\phi_a/\phi_o$ the relative temperature of the air, $\nu=\gamma\phi_o$ the temperature--density coupling strength, and $\mathrm{De} = w_o\lambda_d/L$ the Deborah number. The boundary conditions read
\begin{equation}
\begin{aligned}
  z = 0:& \quad A = 1,\;\; w = 1,\;\; \phi = 1,\\
  z = 1:& \quad w = \alpha.
\end{aligned}
\label{eq:bcdl}
\end{equation}
Here, the draw ratio $\alpha=w_L/w_o$, the ratio of the take-up velocity to the extrusion velocity, measures the extent to which the filament is drawn. The dimensionless nRP fiber model thus forms a boundary-value problem consisting of Eqs.~\eqref{eq:massdl}--\eqref{eq:energydl} and the boundary conditions~\eqref{eq:bcdl}, whose solution depends on several dimensionless parameters. In the next section identifies which of the microstructure-dependent parameters most strongly influences the spinning process.

\section{Forward solutions and parameter study}\label{sec:rd}
This section examines the physical significance of the model parameters and their influence on fiber processing. The dimensionless parameters of the nnRP fiber model (Sec.~\ref{sec:model}) are of two kinds. The draw ratio $\alpha$, the inertia number $D_1$, the heat-convection parameter $D_5$, the relative air temperature $\phi_r$, and the temperature-density coupling $\nu$ are set by the operating conditions of the spinline and the material properties of the melt. The Deborah number $\mathrm{De}=w_o\lambda_d/L$, which contains the reptation time $\lambda_d$ of the entangled chains, and the CCR parameter $\beta$, which measures the strength of convective constraint release, are the only parameters that originate from the constitutive equation~\eqref{eq:eqctv} and therefore depend on the macromolecular structure of the melt. Hence, these parameters, $\mathrm{De}$ and $\beta$, cannot be prescribed independently or measured directly during spinning. In the following subsections, we solve the nnRP model, Eqs.~\eqref{eq:massdl}--\eqref{eq:energydl} along with the boundary conditions~\eqref{eq:bcdl},  to determine which of these two parameters more strongly influences the spinning process by using the collocation solver \texttt{solve\_bvp} of SciPy~\cite{virtanen2020scipy}, which controls the residual of the collocation polynomial and refines the mesh adaptively. The process parameters used in this study are close to those reported in~\cite{banerjee2026,dhadwal2011numerical}.

\subsection{Effects of the Deborah number and of the CCR parameter}\label{sec:para}
\begin{figure}[H]
\centering
\includegraphics[width=1.05\linewidth]{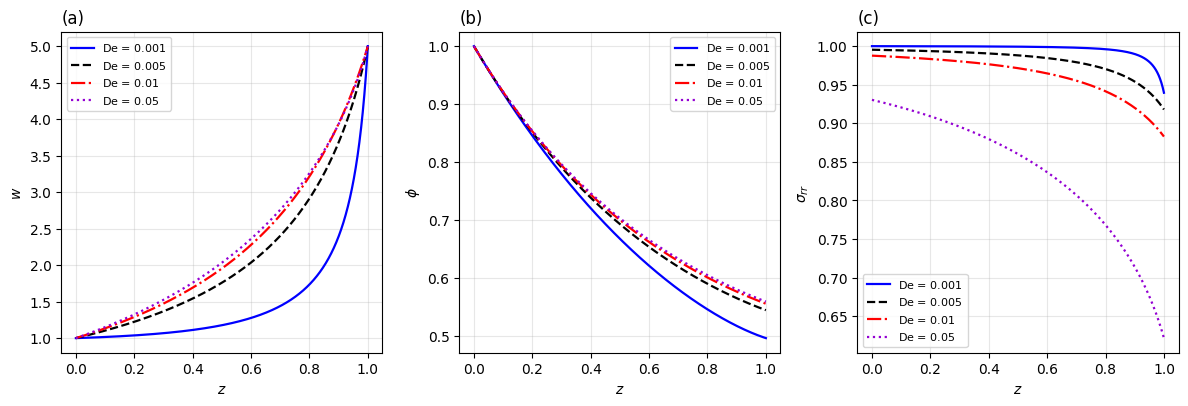}
\caption{(a) Velocity, (b) temperature and (c) radial stress $\sigma_{rr}$ profiles for different values of $\mathrm{De}$ with $\alpha=5$, $\beta=0.5$, $D_1=0.01$, $D_5=1.0$, $\phi_r=0.147$ and $\nu=0.2$.}
\label{fig:De_wt}
\end{figure}

\begin{figure}[H]
\centering
\includegraphics[width=1.0\linewidth]{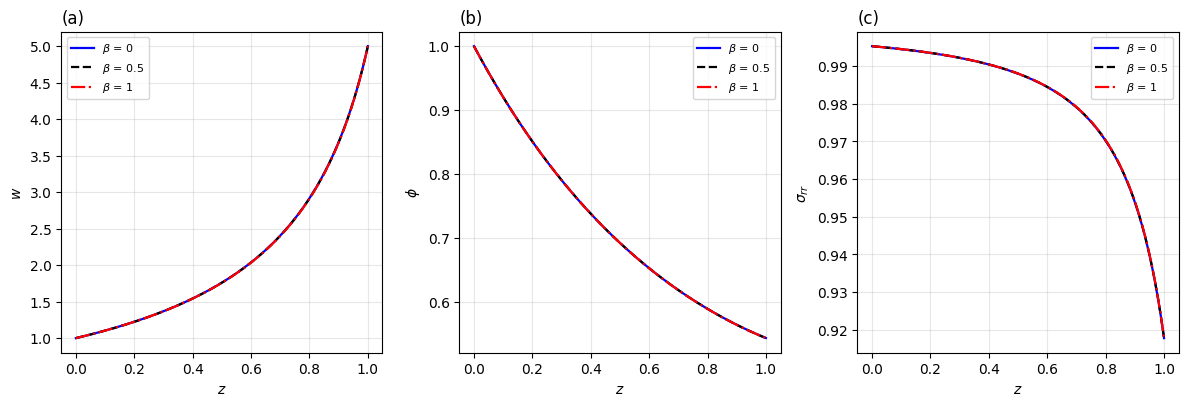}
\caption{(a) Velocity, (b) temperature and (c) radial stress $\sigma_{rr}$ profiles for different values of $\beta$ with $\alpha=5$, $\mathrm{De}=0.005$, $D_1=0.01$, $D_5=1.0$, $\phi_r=0.147$ and $\nu=0.2$.}
\label{fig:beta_wt}
\end{figure}

The effect of the Deborah number is illustrated in Fig.~\ref{fig:De_wt}, whereas the influence of the CCR parameter is depicted in Fig.~\ref{fig:beta_wt}, which clearly shows that the influence of $\beta$ is negligible, whereas $\mathrm{De}$ plays a central role. As $\mathrm{De}$ increases, stress relaxation becomes slower and, as a result, velocity decreases (left panel of Fig.~\ref{fig:De_wt}. The faster filament has less time to cool, and the temperature is correspondingly higher (right panel of Fig.~\ref{fig:De_wt}). Unlike the Deborah effect, the CCR parameter has negligible influence on fiber velocity and temperature because the nnRP model lacks a stretching effect. This indicates that flow during the spinning process cannot disrupt the entanglement network; therefore, the chain orientation relaxes almost entirely through reptation. The result is consistent with prior findings of Banerjee \textit{et al.}~\cite{banerjee2026}.
This parameter study motivates estimating the Deborah number from measured data. Moreover, for the parameter values considered here, the radial stress remains strictly between zero and one along the whole spinline (Figs.~\ref{fig:De_wt}c and~\ref{fig:beta_wt}c). In the following subsection, we therefore set up the identification of the Deborah number using an IPINN formulation. First, we test it on synthetic data generated by the numerical BVP solver, and then we estimate it from the experimental data.

\section{Inverse identification of the Deborah number from numerically obtained data }\label{sec:pinn}
The nnRP fiber model presented in Subsec.~\ref{sec:nd} can be formulated in terms of three fiber variables, namely, the velocity $w$, the radial stress $\sigma_{rr}$, and the temperature $\phi$. The axial stress $ \sigma_{zz} $ can be determined using the stress constraint given in Eq.~\eqref{eq:tracedl}. For convenience, we denote $\sigma=\sigma_{rr}$. Accordingly, the residual equations in terms of the three variables $\phi$, $w$, and $\sigma$ are given by:
\begin{equation}
\begin{aligned}
\mathcal{R}_{\phi}
&=
\frac{d\phi}{dz}
+
D_5\sqrt{\frac{1}{\rho w}}\,
(\phi-\phi_r),
\\[4pt]
\mathcal{R}_{w}
&=
a_{11}\frac{dw}{dz}
+
a_{12}\frac{d\sigma}{dz}
-
b_1 \frac{d\phi}{dz},
\\[4pt]
\mathcal{R}_{\sigma}
&=
a_{21}\frac{dw}{dz}
+
a_{22}\frac{d\sigma}{dz}
-
b_2,
\end{aligned}
\label{eq:resi}
\end{equation}
where $\mathcal{R}_{\phi}$, $\mathcal{R}_{w}$, and $\mathcal{R}_{\sigma}$ denote the residuals associated with the temperature, velocity, and stress profiles, respectively and the coefficients $a_{ij}$ and $b_i$ are defined as follows:
\begin{equation*}\label{eq:coef}
\begin{aligned}
a_{11} &= D_1 + \frac{3(1-\sigma)}{\rho w^{2}}, \quad a_{12} = \frac{3}{\rho w}, \quad a_{21} =  \sigma + 2(1-\sigma)\left[(1+\beta)\sigma-\beta\right], \\
a_{22} &= w, \quad b_1 = -\frac{3\nu\,(1-\sigma)}{\rho^{2} w}, \quad b_2 = \frac{1-\sigma}{\mathrm{De}}.
\end{aligned}
\end{equation*}
To enforce the boundary condition given in Eq.~\eqref{eq:bcdl}, we introduce the functions $\hat{\phi}$, $\hat{w}$, and $\hat{\sigma}$ to approximate the temperature, velocity, and radial stress profiles in the spinning process, respectively, and defined as:
\begin{equation}\label{eq:hat}
\begin{aligned}
\hat{\phi}(z)&=1+z\,\mathcal{N}_1(z),\\
\hat{w}(z)&=1+(\alpha-1)z + z(1-z)\,\mathcal{N}_2(z),\\
\quad\hat{\sigma}_{rr}(z)&=\mathsf{S}\bigl(\mathcal{N}_3(z)\bigr).
\end{aligned}
\end{equation}
Here, $\mathcal{N}_1$, $\mathcal{N}_2$ and $\mathcal{N}_3$ denote the outputs of the neural network as shown in Fig.~\ref{fig:pinn_architecture}. The sigmoid function $\mathsf{S}(x)=1/(1+\exp(-x))$ is used to bound the radial stress component in the unit interval (see Sec.~\ref{sec:rd}). The following subsection describes the architecture of the artificial neural network used to approximate the nnRP fiber model.

\subsection{Neural network architecture for approximating the nnRP fiber model}
\begin{figure}[H]
\centering
\begin{tikzpicture}[>=latex,scale=1]
\node[circle,draw,fill=green!20] (z) at (0,0) {};
\node at (-0.38,0) {$z$};
\foreach \y in {2,1,0,-1,-2}{\node[circle,draw,fill=blue!15] (h1\y) at (2,\y) {};}
\foreach \y in {2,1,0,-1,-2}{\node[circle,draw,fill=blue!15] (h2\y) at (4,\y) {};}
\foreach \y in {2,1,0,-1,-2}{\node[circle,draw,fill=blue!15] (h3\y) at (6,\y) {};}
\node[circle,draw,fill=red!20] (t) at (8,1) {};
\node[circle,draw,fill=red!20] (a) at (8,0) {};
\node[circle,draw,fill=red!20] (s) at (8,-1) {};
\node[right] at (8.3,1) {$\mathcal{N}_1$};
\node[right] at (8.3,0) {$\mathcal{N}_2$};
\node[right] at (8.3,-1) {$\mathcal{N}_3 $};
\foreach \y in {2,1,0,-1,-2}{\draw (z) -- (h1\y);}
\foreach \i in {2,1,0,-1,-2}{\foreach \j in {2,1,0,-1,-2}{\draw (h1\i) -- (h2\j);}}
\foreach \i in {2,1,0,-1,-2}{\foreach \j in {2,1,0,-1,-2}{\draw (h2\i) -- (h3\j);}}
\foreach \i in {2,1,0,-1,-2}{\draw (h3\i) -- (t);\draw (h3\i) -- (a);\draw (h3\i) -- (s);}
\node[draw,rectangle] (de) at (4,3.6) {trainable $\ell$,\quad $\mathrm{De}^*=e^{\ell}$};
\node[draw,rectangle] (loss) at (11.6,3.6) {loss $\mathcal{L}$};
\draw[->,thick] (de) -- (loss);
\draw[->,thick] (11.6,1.4) -- (loss);
\end{tikzpicture}
\caption{Architecture of the IPINN used for the inverse identification of the Deborah number. The network consists of three hidden layers, each containing 32 neurons; five neurons per layer are shown for illustration.}
\label{fig:pinn_architecture}
\end{figure}
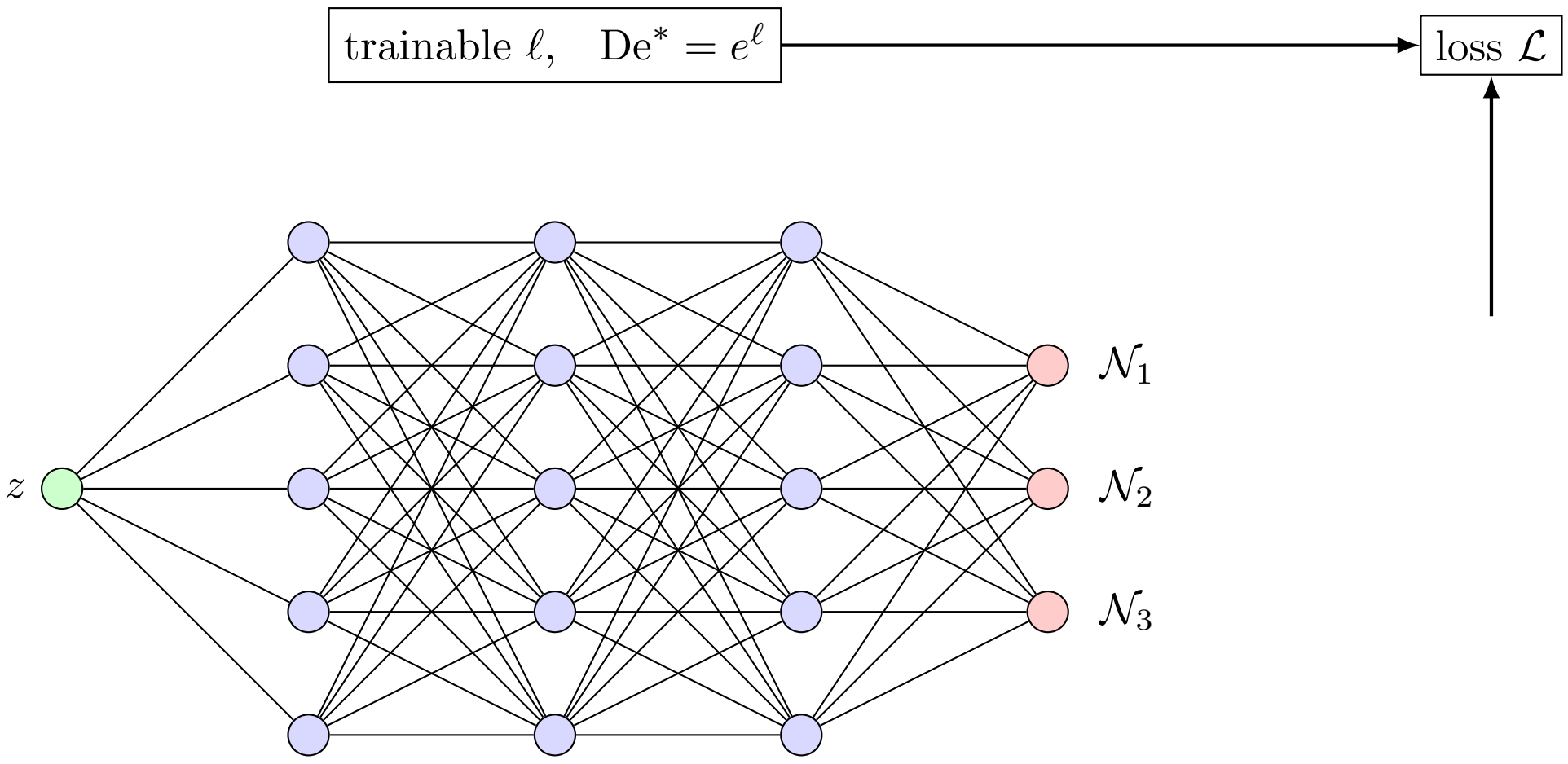

The three outputs $\mathcal{N}_{1}$, $\mathcal{N}_{2}$ and $\mathcal{N}_{3}$ in Eq.~\eqref{eq:hat} are produced by a single fully connected network with three hidden layers of $32$ neurons each, the hyperbolic tangent as the activation function and a linear output layer (Fig.~\ref{fig:pinn_architecture}). The network contains a total of $2275$ weights and biases. The weights are initialized using the Glorot scheme~\cite{glorot2010understanding}, while all biases are initially set to zero, except for the bias associated with the third output neuron, which is set to $2.94$. This choice biases the initial prediction of the radial stress towards $0.95$, slightly below its equilibrium value $\sigma=1$, consistent with the numerical observations reported in Sec.~\ref{sec:rd}. The derivatives of the network outputs with respect to $z$ are computed by automatic differentiation~\cite{baydin2018automatic}. The unknown Deborah number is parameterized as $\mathrm{De}^*=\exp(\ell)$ to ensure its positivity, where $\ell$ is a trainable scalar parameter estimated simultaneously with the network parameters.
Next, the physics-based loss function incorporates the residuals defined in Eq.~\eqref{eq:resi}, evaluated at $N_f = 200$ uniformly spaced collocation points, to enforce the fiber equations given in Sec.~\ref{sec:model}, defined as
\begin{equation*}\label{eq:lp}
\mathcal{L}_{\mathrm{Phy}}
=
\eta_{\phi}\,
\frac{1}{N_f}
\sum_{i=1}^{N_f}
\mathcal{R}_{\phi,i}^{2}
+
\eta_{w}\,
\frac{1}{N_f}
\sum_{i=1}^{N_f}
\mathcal{R}_{w,i}^{2}
+
\eta_{\sigma}\,
\frac{1}{N_f}
\sum_{i=1}^{N_f}
\mathcal{R}_{\sigma,i}^{2}\,\,\,,
\end{equation*}
where the weights $\eta_{\phi}$, $\eta_{w}$, and $\eta_{\sigma}$ of the temperature, momentum and stress residuals are all set to one. The observations are the velocity, temperature, and the radial stress at $N_d=51$ equidistant points; so that the data loss is
\begin{equation*}\label{eq:ld}
\mathcal{L}_{\mathrm{data}}
=
\frac{1}{N_d}
\sum_{i=1}^{N_d}
\left[
\left(
\hat{w}_i-w_i^{\mathsf{d}}
\right)^2
+
\left(
\hat{\phi}_i-\phi_i^{\mathsf{d}}
\right)^2
+\left(
\hat{\sigma}_i-\sigma^{\mathsf{d}}
\right)^2
\right].
\end{equation*}
Here, the subscript $i$ denotes the observation point and the superscript $\mathsf{d}$ denotes data. Accordingly, the total loss function is defined as,
\begin{equation}\label{eq:total}
\mathcal{L}
= \kappa_p\,\mathcal{L}_{\mathrm{Phy}}
+
\kappa_d\,\mathcal{L}_{\mathrm{data}},
\end{equation}
where $\kappa_p=1$ and $\kappa_d=0.01$ are the weights assigned to the physics and data losses, respectively. To mimic measurement uncertainty, multiplicative Gaussian noise is added to the synthetic observations of the velocity, temperature, and radial stress as follows:
\begin{equation*}\label{eq:noise}
u^{\mathsf{d}}_i = u(z_i)\,\bigl(1+\eta\,\varepsilon_i\bigr),\qquad \varepsilon_i\sim\mathcal{N}(0,1)\ \text{independent},\qquad u\in\{w,\phi, \sigma\}
\end{equation*}
Here, $u(z_i)$ denotes the numerical solution obtained in Fig.~\ref{fig:De_wt} for $\mathrm{De}=0.005$, evaluated at the $i$-th of the $N_d=51$ equidistant observation points. The relative noise level is given by $\eta\in\{0,\,0.01,\,0.02,\,0.05\}$. For each noise level, the inverse PINN is trained using $10$ independent random seeds, with each seed determining both the network initialization and the noise realization. The training procedure is described in the following subsection.

\subsection{Training procedure and the Deborah number estimation}\label{sec:train}
\begin{figure}[H]
\centering
\begin{subfigure}[b]{0.48\linewidth}
    \centering
\includegraphics[width=\linewidth]{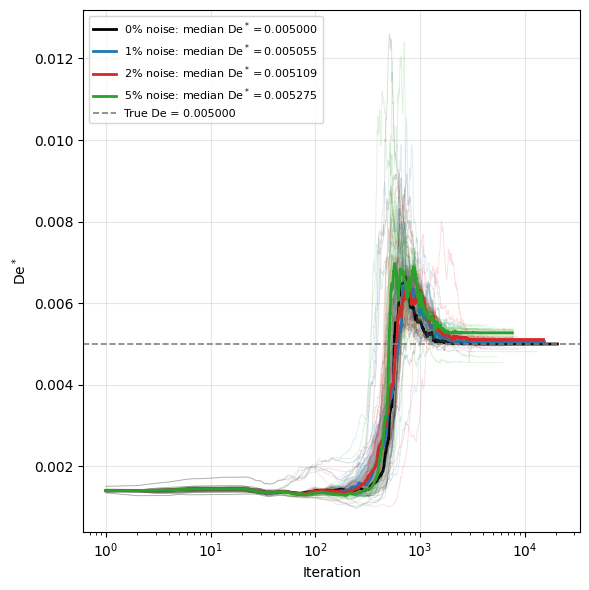}
    \caption{Estimation of $\mathrm{De}^*$.}
    \label{fig:De_esti}
\end{subfigure}
\hfill
\begin{subfigure}[b]{0.48\linewidth}
    \centering
    \includegraphics[width=\linewidth]{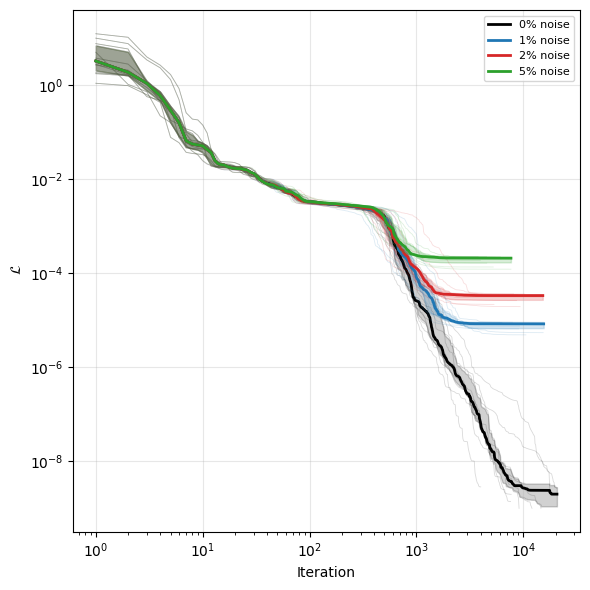}
    \caption{Convergence of the total loss.}
    \label{fig:De_esti_loss}
\end{subfigure}
\caption{Convergence behavior of the inverse PINN estimation for
different noise levels: (a) evolution of the estimated Deborah
number and (b) convergence of the total loss. Thin curves represent
individual runs with ten independent random seeds, while thick
curves indicate the corresponding median trajectories.}
\label{fig:convergence_estimation}
\end{figure}

The network parameters and the unknown Deborah number, through the scalar parameter $\ell$, are optimized simultaneously by minimizing the total loss~\eqref{eq:total} with the limited-memory quasi-Newton method L-BFGS~\cite{liu1989limited}, which approximates the inverse Hessian of the loss from the most recent gradient differences and thus achieves fast convergence without forming or storing the full Hessian. The gradient of $\mathcal{L}$ with respect to all parameters, including $\ell$, is computed via automatic differentiation. All computations are performed in double precision using JAX~\cite{jax2018github}. The optimization starts from a randomly initialized network and from the initial guess $\mathrm{De}^*_o=10^{-3}$.  The iteration is stopped by a prescribed tolerances in such a way that it terminates as soon as one of the following criterion holds:
\begin{enumerate}
    \item[(i)] The loss falls below $10^{-9}$;
    \item[(ii)] the relative decrease in the loss over the last $100$
    iterations is less than $10^{-6}$, i.e.,
    \(
    \mathcal{L}_{k-100}-\mathcal{L}_{k}
    <10^{-6}\,\mathcal{L}_{k-100},
    \)
    where $k$ denotes the current iteration number.
\end{enumerate}
Since the attainable loss depends on the noise level, a single absolute loss tolerance is insufficient as a standalone termination criterion across all noise levels. Therefore, termination criterion (ii) governs the noisy cases. Nevertheless, the same termination conditions are applied across all noise levels and random seeds. The complete procedure is summarized in Algorithm.~\ref{alg:pinn}.
\begin{algorithm}[H]
\caption{Inverse PINN identification of $\mathrm{De}$ with L-BFGS}
\label{alg:pinn}
\begin{algorithmic}[1]
\Require data $\{z_j,\tilde\phi_j,\tilde w_j,\tilde\sigma_j\}_{j=1}^{N_d}$, collocation points $\{z_i\}_{i=1}^{N_f}$, weight $\kappa_d$, tolerances $\varepsilon_{\mathcal L}=10^{-9}$, $\varepsilon_r=10^{-6}$
\State Initialise the network weights by the Glorot rule, set the output bias of $\sigma_{rr}$ to $\ln(0.95/0.05)$ and set $\ell=\ln\mathrm{De}_o^{*}$ with $\mathrm{De}_o^{*}=10^{-3}$
\Repeat \Comment{iteration $k=1,2,\dots$}
  \State Form $\hat\phi=1+zN_1$, $\hat w=1+(\alpha-1)z+z(1-z)N_2$, $\hat\sigma=1/(1+e^{-N_3})$ and $\mathrm{De}^*=e^{\ell}$
  \State Compute $z$-derivatives by automatic differentiation and the residuals $R_\phi$, $R_w$, $R_\sigma$ at $\{z_i\}$
  \State $\mathcal L_k=\mathcal L_{\rm PDE}+\kappa_d\mathcal L_{\rm data}$; compute $\nabla\mathcal L_k$ with respect to the weights and $\ell$
  \State Update all unknowns by one L-BFGS step with line search
\Until{$\mathcal L_k<\varepsilon_{\mathcal L}$ \textbf{or} $\mathcal L_{k-100}-\mathcal L_k<\varepsilon_r\,\mathcal L_{k-100}$}
\State \Return $\mathrm{De}^*=e^{\ell}$ and the fields $\hat\phi,\hat w,\hat\sigma$
\end{algorithmic}
\end{algorithm}
Finally, the estimated Deborah numbers for noise levels of $0\%$, $1\%$, $2\%$ and $5\%$, obtained using ten independent random seeds for each noise level, are compared with the true value $\mathrm{De}=0.005$, indicated by the dashed horizontal line in the left panel of Fig.~\ref{fig:convergence_estimation}. The corresponding convergence profiles of the total loss are shown in the right panel of Fig.~\ref{fig:convergence_estimation}.
Table.~\ref{tab:pinnDe} reports the values of $\mathrm{De}^*$ recovered by the IPINN together with their errors. Remarkably, the estimated Deborah number agrees almost perfectly with its true value in the noise-free case, with a median relative error of just $0.0013\%$.
\begin{table}[H]
\centering
\begin{tabular}{@{}cccc@{}}
\toprule
Noise $\eta$ & Median $\mathrm{De}^*$ & Median error (\%) & Mean error (\%) \\
\midrule
$0\%$ & 0.005000 & 0.0013 & 0.0014 \\
$1\%$ & 0.005054 & 1.3692 & 1.1948 \\
$2\%$ & 0.005109 & 2.7403 & 2.3861 \\
$5\%$ & 0.005274 & 6.7707 & 5.9258 \\
\bottomrule
\end{tabular}
\caption{Identified Deborah number $\mathrm{De}^*$ and its relative error with respect to the true value $\mathrm{De}=0.005$ for different noise levels. The median and mean errors are calculated over 10 random seeds at each noise level.}
\label{tab:pinnDe}
\end{table}
As the noise increases, the estimation error rises gradually, with median relative errors of approximately $1.4\%$, $2.7\%$, and $6.8\%$ for noise levels of $1\%$, $2\%$, and $5\%$, respectively. Notably, even at the highest noise level, the estimated Deborah number remains within $7\%$ of its true value, demonstrating the accuracy and robustness of the proposed method in recovering the Deborah number for the nRP fiber model and highlighting its potential for parameter identification from experimental measurements. In the next section, we estimate the Deborah number from an experimental data and will validate using the forward numerical solver.

\section{Deborah number estimation from industrial data}\label{sec:industrial}
\begin{figure}[H]
     \centering
\includegraphics[width=1.0\linewidth]{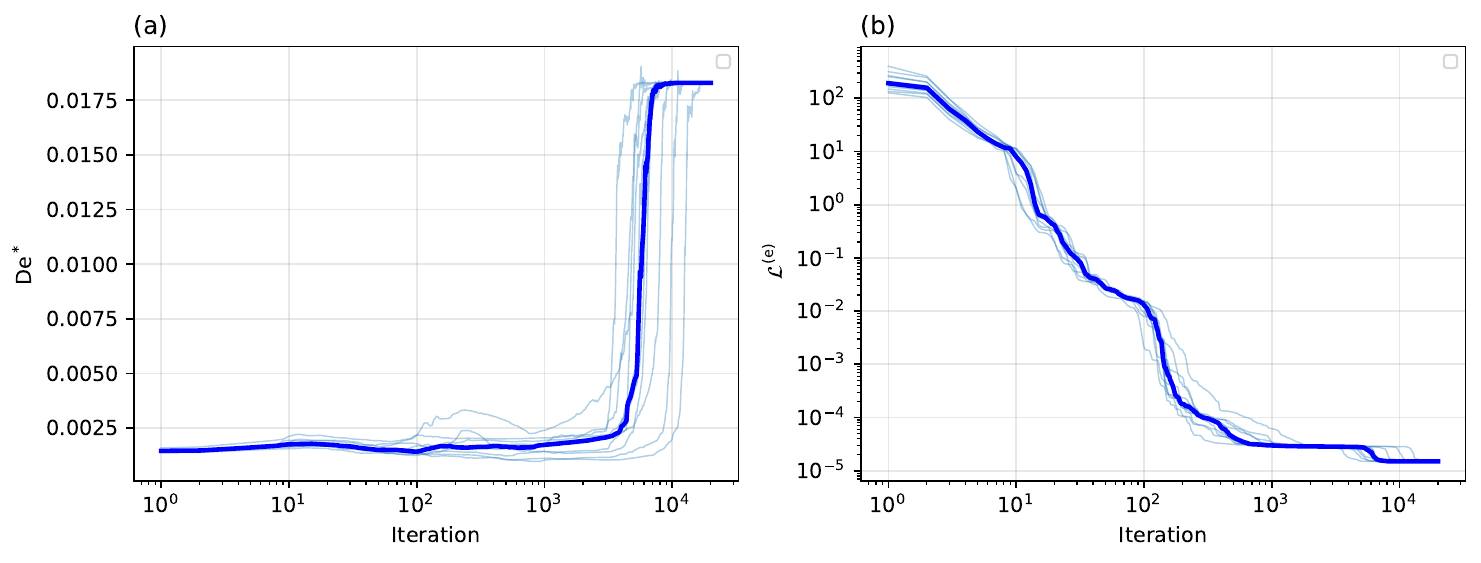}
   \caption{(a) Evolution of the estimated Deborah number, $\mathrm{De}^*$, from experimental velocity measurements. (b) Corresponding loss convergence histories. Thin curves represent the individual runs, while thick curves indicate the median trajectories over the 10 independent realizations.}
    \label{fig:esti_De_l}
\end{figure}

\begin{figure}[H]
    \centering
    \includegraphics[width=1.0\linewidth]{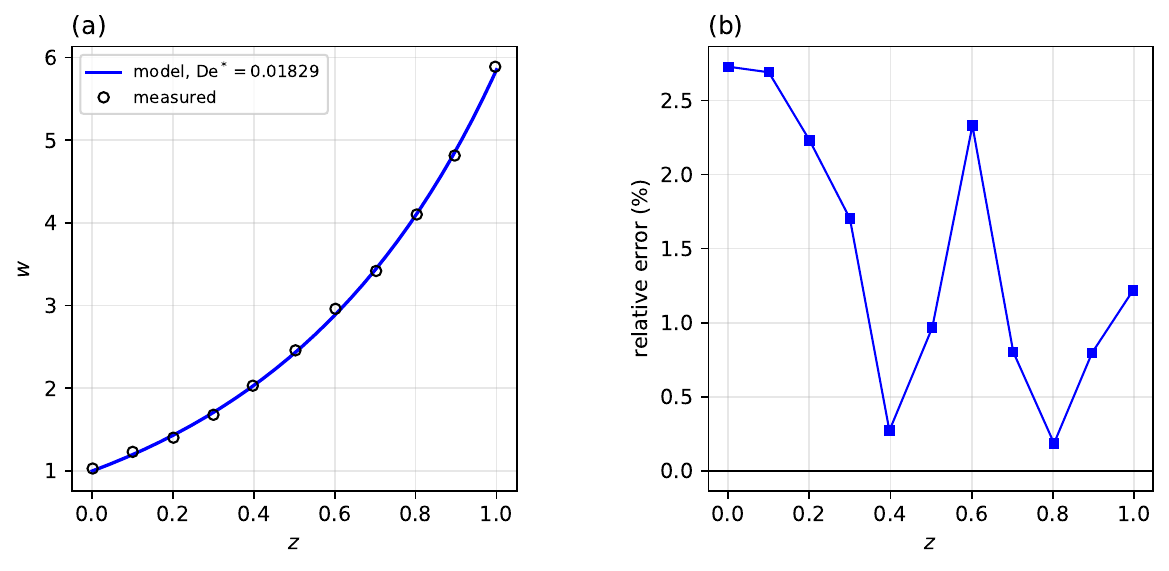}
   \caption{Comparison of the predicted and measured velocity profiles and the corresponding relative errors. (a) Model-predicted velocity profile using the estimated Deborah number, $\mathrm{De}^*=0.01829$, compared with the experimental measurements. (b) Relative error between the predicted and measured velocity values at the corresponding spatial locations.}
    \label{fig:velocity_error}
\end{figure}

Liu et al.~\cite{liu2019numerical} reported that the rheological behavior of the polystyrene melt can be described using an RP fluid model. On this basis, we estimate the Deborah number using the nnRP model described in Sec.~\ref{sec:model} from the experimental spinning data for the velocity profile of polystyrene fluid reported in~\cite{banerjee2027,papanastasiou1987fiber}, which were originally obtained by Zeichner~\cite{zeichner1973} with draw ratio $\alpha=5.81$. The additional data obtained from~\cite{banerjee2027} as $D_1=0.01$, $D_5=1$, $\phi_r=0.147$, and $\nu=0.2$. We consider the CCR parameter to be $\beta=0.5$. Since only experimental velocity data is available, we define the total loss function as follows:
\begin{equation}\label{eq:loss_exp}
\mathcal L^{(e)}=\frac{1}{N_f}\sum_{i=1}^{N_f}\Big[\mathcal R_\phi(z_i)^2+\mathcal{R}_w^{(\rm e)}(z_i)^2+\mathcal R_\sigma(z_i)^2\Big]
+\frac{\kappa_d}{N_d}\sum_{j=1}^{N_d}\big(\hat w(z_j)-w_j^{(\rm e)}\big)^2.
\end{equation}
Here, the number of collocation points is $N_f=200$, the number of measurement positions at  $z_j$ is $N_d=11$, and the weight parameter corresponding to the data loss considered in Eq.~\eqref{eq:loss_exp} is $\kappa_d=0.01$. The modified velocity residual  $\mathcal{R}_w^{(\rm e)}$ is introduced in Eq.~\eqref{eq:loss_exp} to increase the weight of the velocity in the IPINN training process and is defined as  $\mathcal{R}_w^{(\rm e)}=\mathcal{R}_{w}/\mathrm{De}^{*}$, where $\mathcal{R}_{w}$ is defined in Sec.~\ref{sec:pinn}. Finally, the left panel of Fig.~\ref{fig:esti_De_l} illustrates the estimated Deborah number from experimental data, while the right panel depicts the corresponding loss profiles for $10$ realizations. 
The estimated Deborah number, $\mathrm{De}^*$, exhibits very little variation across the 10 independent realizations (see Fig.~\ref{fig:esti_De_l}). The median and mean estimates are $0.018291$ and $0.018283$, respectively, while the minimum and maximum estimates are $0.018245$ and $0.018298$. The corresponding standard deviation is only $1.60\times 10^{-5}$, indicating excellent consistency and robustness in the parameter estimation. To further validate the accuracy of the Deborah number identified by the IPINN, we use the estimated value of $\mathrm{De}^*$ to compute the velocity profile using a numerical solver. The computed velocity profile is again compared with the experimental measurements in the left panel of Fig.~\ref{fig:velocity_error}, while the right panel shows the corresponding absolute error.
The relative root-mean-square error (RMSE) was $1.7\%$, indicating good agreement with the experimental data and supporting the validity of the estimated Deborah number.

\section{Conclusion}\label{sec:con}
This study employs an inverse physics-informed neural network (IPINN) to identify the value of the most influential macromolecular parameter in the non-isothermal, non-stretching Rolie–Poly (nnRP) boundary-value model of fiber spinning. A parameter study of macromolecular parameters using a numerical boundary-value solver indicates that the Deborah number, which corresponds to the reptation relaxation time, significantly influences the fiber variable throughout the spinline. In contrast, the convective-constrain-release parameter has a negligible influence. Accordingly, the Deborah number is selected as the unknown parameter for inverse identification. The IPINN framework recovers the Deborah number with consistent results across ten independent realizations by using the L-BFGS method, incorporating data from the numerical forward solver with multiplicative noise, and following a tolerance-based termination criterion. These results demonstrate the robustness of the IPINN framework for the nnRP fiber model and provide further confidence in its applicability to experimental data. Therefore, the framework is further employed to estimate the Deborah number using available experimental velocity data from polystyrene melt spinning. The estimated Deborah number is then substituted into the nnRP fiber model, which is solved again using a numerical forward solver to obtain the velocity profile. Finally, the computed velocity profile shows good agreement with the experimental velocity, validating the IPINN framework for the nnRP model. Despite the promising results, extending the IPINN framework to unsteady, higher-dimensional, and stretched Rolie-Poly polymer melt flows remains challenging. Future work will address these extensions and investigate the performance of different optimization algorithms to improve the accuracy and efficiency of inverse parameter identification.
\bibliographystyle{ieeetr}
\bibliography{ref}

\end{document}